\documentclass[conference]{IEEEtran}
\IEEEoverridecommandlockouts

\usepackage{cite}
\usepackage{amsmath,amssymb,amsfonts}
\usepackage{graphicx}
\graphicspath{{figures/}}
\usepackage{textcomp}
\usepackage{xcolor}
\usepackage{booktabs}
\usepackage{pifont}
\usepackage{listings}
\usepackage[hyphens]{url}

\newcommand{\Uq}{\mathcal{U}}          % uniqueness
\newcommand{\Sm}{\mathcal{S}}          % similarity
\newcommand{\Inc}{\mathcal{I}}         % inclusion
\newcommand{\rel}[2]{#1 \rightarrow #2}
\newcommand{\sys}{\textsc{Flekhs}}

\definecolor{addgreen}{RGB}{0,140,60}
\definecolor{delred}{RGB}{200,30,30}

\newcommand{\minus}[1]{\textcolor{delred}{\,($-$#1)}}
\definecolor{chgorange}{RGB}{230,120,0}

\newcommand{\cv}[2]{\makebox[1.6em][r]{#1}\makebox[2.6em][l]{#2}}
\newcommand{\pchg}[2]{\textcolor{chgorange}{($#1 = #2$)}}
\newcommand{\cmark}{\textcolor{addgreen}{\ding{51}}}

\usepackage[most]{tcolorbox}
\newtcolorbox{examplebox}[1][Example]{enhanced, title={#1}, fonttitle=\bfseries\small,
  colback=white, colframe=black, coltitle=white, arc=2mm, boxrule=0.6pt,
  left=4pt, right=4pt, top=3pt, bottom=3pt, toptitle=1pt, bottomtitle=1pt,
  before skip=6pt, after skip=6pt, float, floatplacement=tb}

\definecolor{jsonkey}{HTML}{1B7F3B}
\definecolor{jsonsub}{HTML}{1D5FC0}
\definecolor{jsonsubsub}{HTML}{C0392B}
\definecolor{jsonelide}{HTML}{9A9A94}
\definecolor{jsonnote}{HTML}{6E6E68}
\lstdefinestyle{json}{rulecolor=\color{black}, framerule=0.6pt, escapeinside={(*}{*)},
  stringstyle=\color{jsonkey}, morestring=[b]", showstringspaces=false,
  morecomment=[l]{//}, commentstyle=\color{jsonnote}\itshape,
  literate={...}{{\textcolor{jsonelide}{...}}}3}

\newcommand{\jsub}[1]{\textcolor{jsonsub}{"#1"}}
\newcommand{\jsubsub}[1]{\textcolor{jsonsubsub}{"#1"}}

\makeatletter
\def\lst@makecaption#1#2{\@makecaption{#1}{#2}\par\vspace{5pt}}
\makeatother

\begin{document}
\bstctlcite{IEEEexample:BSTcontrol}

\title{FLEKHS: Flexible Knowledge Harvesting with Human-in-the-Loop for Clinical Applications}

\author{\IEEEauthorblockN{Jyotishka Das}
\IEEEauthorblockA{\textit{CentraleSupélec} \\
\textit{Université Paris-Saclay}\\
Paris, France \\
jyotishka.das@centralesupelec.fr}
\and
\IEEEauthorblockN{Francesca Bugiotti}
\IEEEauthorblockA{\textit{LISN} \\
\textit{Université Paris-Saclay}\\
Paris, France \\
francesca.bugiotti@lisn.fr}
\and
\IEEEauthorblockN{Paul-Henry Cournède}
\IEEEauthorblockA{\textit{CentraleSupélec} \\
\textit{Université Paris-Saclay}\\
Paris, France \\
paul-henry.cournede@centralesupelec.fr}
}

\IEEEaftertitletext{\vspace{-0.6\baselineskip}\centering\small
  Installation guide: \url{https://github.com/dasjyotishka/FLEKHS}\par\vspace{0.6\baselineskip}}
\maketitle

\begin{abstract}
We present FLEKHS, which harvests a knowledge base for clinical trial applications inside a MongoDB
database without a large language model. Sensitive data never leave the server, and humans keep
oversight, as clinical settings require.
From collections that are flat, partly nested or fully nested, FLEKHS infers containment and
associative relationships through heuristics and semantic similarity, and stores them as a pseudo-graph
with an inference state that records every proposal and every human decision. The inference is
explainable, and the user can change thresholds, edit relationships and re-infer before validating
each step. The validated knowledge base can then be used by users to convert a set of attributes and conditions into a MongoDB read-only query.
\end{abstract}


% ===============================================================================
\section{Introduction}
% ===============================================================================

Modern clinical trials produce heterogeneous \emph{biological} data, from biopsies, gene profiling
and flow cytometry, alongside \emph{clinical} data from electronic case report forms, treatments, progression and survival. With personalized therapies, both must be
monitored \emph{while} the trial is running, so that the next clinical intervention can be proposed. As new instruments, panels and timepoints keep being introduced during the trial, a 
relational schema fixed in advance is hard to maintain. A flexible document schema can handle these changes, but leaves the relationships
between entities partly declared or implicit. Data exploration, survival analysis, machine
learning and AI agents, however, rely upon these relationships.

Clinical data, meanwhile, must not leave the organisation's servers, so an external large language
model (LLM) that inspects the records directly carries regulatory risk. We therefore
\emph{harvest} a knowledge base (KB) from the data itself, determining which entities exist, what they contain, and how
they connect. The resulting KB can be used by customers (for example, a clinician exploring the trial, or an AI agent that reasons over a conceptual model rather than sensitive patient records).

We present \sys{}, which harvests this KB. From the
\emph{entities} of a source, stored as MongoDB collections, it infers properties and relationships in four
steps, each validated by a human. The result is a \emph{pseudo-graph} and an \emph{inference state} that records what the system proposed and
what the human kept, changed, or rejected. The graph is \emph{pseudo} because it is stored in the database in the form of an adjacency list. Our contributions
are (i)~an explainable method that recovers containment and associative relationships from entities
alone, using heuristics and a small local language model (SLM),
(ii)~a review workflow that records every human decision with its evidence, and (iii)~an example of how to use the KB, turning attributes named in plain words into a validated, read-only MongoDB query.

% ===============================================================================
\section{Related Work}
% ===============================================================================

Harvesting a KB from a database requires a conceptual understanding of how the data needs to be represented,
and how the entities, properties and relationships are defined.
\textbf{Knowledge graphs} (KGs) represent entities and their relationships, and are mostly built by experts. GraphRAG can let an LLM build a KG from the
records~\cite{edge2024graphrag}.
\textbf{Schema inference} for JSON, with a parametric algorithm, has been proposed to describe the types and nesting
\emph{within} a collection, but it does not relate collections to each other or attach meaning to
their references~\cite{baazizi2019parametric}.
\textbf{Schema matching} has been proposed to find associations \emph{between} entities with a small language model (SLM) which can be further reranked by an LLM~\cite{liu2025magneto}, with only the uncertain matches
being deferred to a person~\cite{seedat2025bootstrapping}. It, however, aligns two given schemas rather than recover the references inside one, and relies
on large models.
\textbf{Keyword search} has been proposed to connect the records matching a few words through the keys of the schema,
however it also exposes the records to an LLM~\cite{tripathi2026join}. Cloud-based LLMs may require transferring sensitive patient data to external servers, raising privacy concerns. On-premises deployment mitigates this risk but requires substantial computational resources, increasing costs.
\sys{} has been developed to perform data harvesting from schemaless databases \emph{without} exposing the underlying data to an LLM. It relates entities inside and across collections efficiently with
only a local SLM and heuristics. It records every decision and keeps human oversight
while building an interpretable pseudo-graph in a KB.

% ===============================================================================
\section{System Architecture}
% ===============================================================================

\begin{figure}[t]
  \centering
  \includegraphics[width=0.9\columnwidth]{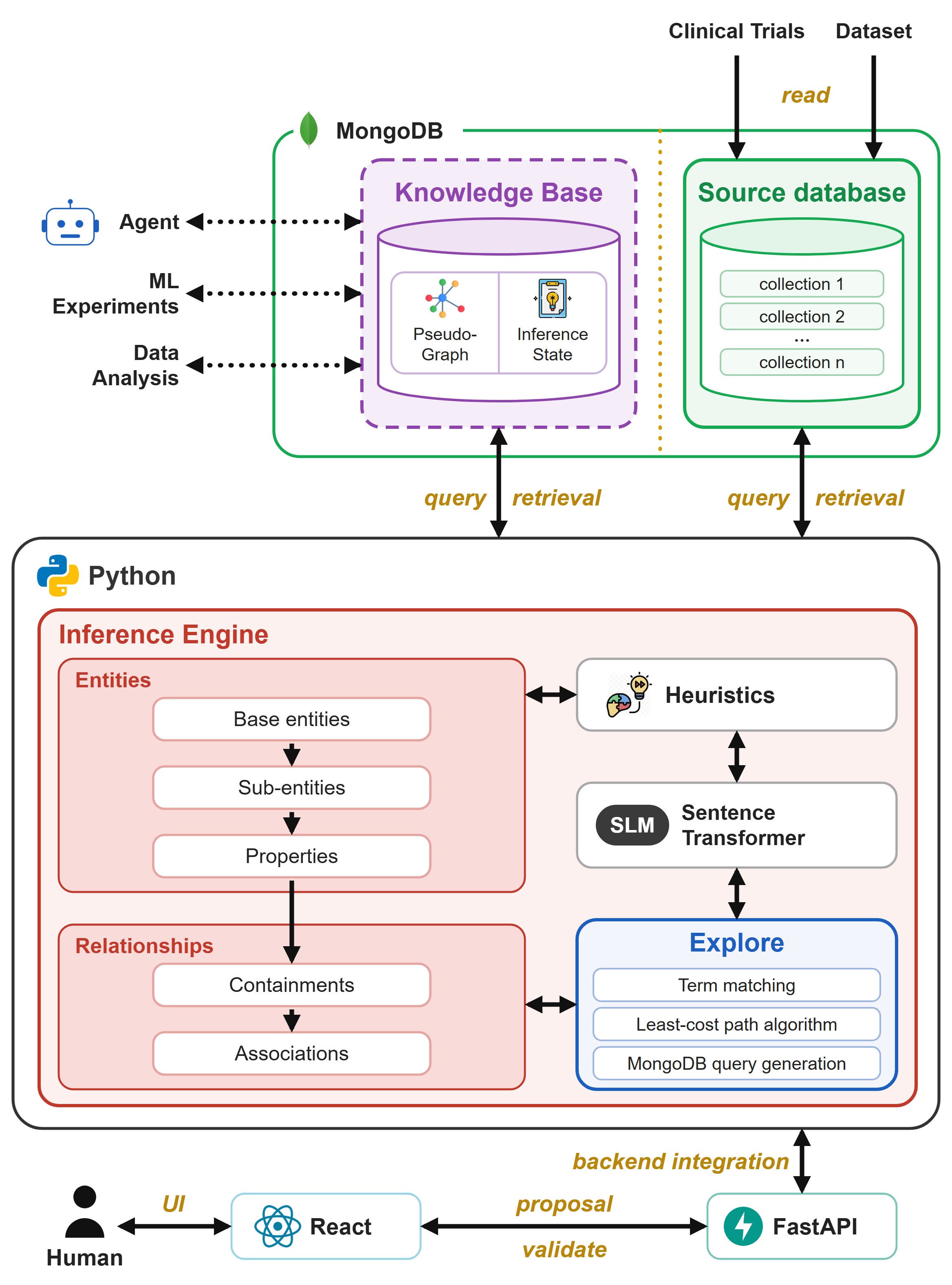}
  \caption{Schematic architecture of \sys{}.}
  \label{fig:architecture}
\end{figure}

\sys{} harvests a KB from a source database in a human-validated workflow
(Fig.~\ref{fig:architecture}).

\subsection{Components}

\begin{itemize}
  \item \textbf{Source database:} a \textbf{MongoDB} database with one collection per entity.
  \item \textbf{Inference engine:} Python code that samples and counts inside MongoDB aggregation
        pipelines through \textbf{PyMongo}, and embeds names with all-MiniLM-L6-v2, a 90\,MB SLM
        that runs on the CPU.
  \item \textbf{KB:} a database \texttt{KB\_<source>}, logically separated from the
        source database, that holds the \textbf{Inference State} of every step and the
        \textbf{Pseudo-Graph} (an adjacency list of the validated entities and their relationships).
  \item \textbf{Review interface:} a \textbf{FastAPI} server that runs inference in the background and
        serves a \textbf{React} application to review and visualize the results.
\end{itemize}

\subsection{Defining Entities and their Relationships}

Every collection is a \emph{base entity}, such as \texttt{IMPOWER150} (Listing~\ref{lst:impower}). A field whose value is an object, or a list of objects, is
a \emph{sub-entity}, such as \texttt{IMPOWER150.GENE\_DATA}, and every other field is a
\emph{property}. An object with more than 50 different field names is kept whole as a \emph{map}. An entity is linked to each sub-entity
nested in it by a \emph{containment} relationship of weight~1. An \emph{associative} relationship
$\rel{A.f}{B.g}$, between base entities or sub-entities, states that a value of property $f$ of
entity $A$ refers to a record of entity $B$ through property $g$.
Only properties holding text or whole numbers are candidates, since decimals are measurements and
booleans are flags, and values are normalised before comparison (trimmed, lower case,
$12.0 \mapsto 12$).
For each candidate, we compute three scores, (1) uniqueness, (2) similarity and (3) inclusion, and
compare them with their thresholds $\tau_U$, $\tau_S$ and $\tau_I$, To determine uniqueness and inclusion, we read a sample of $n(N) = \min(p\% \text{ of } N,\ m)$ documents for each collection of $N$ documents, where $p$ is the sampling percentage and $m$ caps the sample size. By default, $\tau_U = 0.3$, $\tau_S = 0.75$, $\tau_I = 0.8$, $p = 10\%$ and $m = 5{,}000$. Inclusion alone needs a text property with at least $\delta = 5$ different values in the sample. The user can change the parameters to match their tolerance for errors.
Higher thresholds can lead to fewer but reliable relationships, lower ones to more hidden relationships, and larger samples can give more accurate results but slow down the inference.

\textbf{(1) Uniqueness.} The property \(g\) can only be referenced if its values identify the records of \(B\) (like a primary key in a fuzzy sense). Let \(N_B\) be the number of documents of \(B\), and \(S_B\) the set of distinct values of \(g\) in the sample of \(n(N_B)\) documents of \(B\). Using an occupancy-based model assuming uniform value frequencies, we define \(\Uq(B.g) = \min(1, \hat{D}/N_B)\) and estimate the number \(\hat{D}\) of distinct values of \(g\) in \(B\) by solving
\begin{equation}
  \hat{D}\left(1 - e^{-n(N_B)/\hat{D}}\right) = |S_B|, \qquad |S_B| \le \hat{D} \le N_B.
  \label{eq:distinct}
\end{equation} We consider \(g\) an identifier if \(\Uq(B.g) \ge \tau_U\).

\textbf{(2) Similarity.} A referencing property often has a similar name to the one it references, such
as \texttt{patient\_id} and \texttt{ID\_Patient}. We therefore compare the names of $f$ and $g$. Each name is split into words and embedded
by the SLM, and the cosine similarity of the two embeddings $\Sm(A.f, B.g)$ is determined.
We consider the names of $f$ and $g$ similar if $\Sm(A.f, B.g) \ge \tau_S$.

\textbf{(3) Inclusion.} If $f$ references $g$, the values of $f$ should appear in $g$. We accept a value $v$ when $v$ or its last part after a special character is found in $g$ (for example,
\texttt{Patient/123} matches \texttt{123}). Let $S_A$ be the set of distinct values of $f$ in the sample of $n(N_A)$ documents of $A$, where $N_A$ is the number of documents of $A$,
and $F \subseteq S_A$ the values found in $S_B$. Since $S_B$ holds only a share
$c = |S_B|/\hat{D}$ of the values of $g$, we define
\begin{equation}
  \Inc(A.f \subseteq B.g) = \min\!\left(1,\ \frac{|F|}{c\,|S_A|}\right).
  \label{eq:inclusion}
\end{equation}

A candidate that \emph{only} passes uniqueness is either \emph{strong} ($w = 1$) or \emph{weak}
($w = 0.5$), and is discarded otherwise:
\begin{equation}
  w = \begin{cases}
    1   & \text{if } \Sm \ge \tau_S \text{ and } \Inc \ge \tau_I,\\
    0.5 & \text{if } (\Sm \ge \tau_S \text{ and } 0 < \Inc < \tau_I)\\
        & \text{or } (\Sm < \tau_S \text{ and } \Inc \ge \tau_I \text{ and } |S_A| \ge \delta).
  \end{cases}
  \label{eq:weight}
\end{equation}
The last case applies only when $f$ holds text, since small integers match by chance. Finally, three
rules avoid redundant relationships: of $\rel{A.f}{B.g}$ and $\rel{B.g}{A.f}$, only the stronger is
kept; a property with a strong relationship to $B$ loses its weak ones to other properties of $B$;
and two properties that strongly reference the same identifier are not linked to each other, since they
already join through that identifier.

\subsection{Human-in-the-loop Workflow}

In \textbf{Step 1} the user selects the collections (base entities). \textbf{Step 2} samples each
collection and proposes sub-entities, properties and containments. \textbf{Steps 3} and \textbf{4}
propose associations between base entities and those involving sub-entities. Each step starts once
the previous one is validated, and changing a step resets the later ones. Before Steps~3 and~4, the
user may change every parameter and re-infer. A \emph{Review first} section displays the weak proposals first, then the strong ones, and each proposal is accompanied by a sentence explaining its scores. 
The user can accept, reject or change the weight of each relationship through the review interface or through a clickable adjacency matrix cell. Upon validation of the pseudo-graph, the user can export it as an adjacency matrix (CSV) or adjacency list (JSON) for further analysis.

\subsection{Traversing the Pseudo-Graph}\label{sec:explore}

In \textbf{Step 5}, the user, or an agent, queries the source database through the
KB by naming \emph{attributes} in plain words separated by commas, and \emph{conditions} involving those attributes. Each attribute
is matched to an entity (node) or a property through its name or, when the words differ, semantically by the
SLM. The matched nodes are connected by a least-cost path over the validated relationships (edges),
with cost 0 for a containment, 1 for a strong and 2 for a weak association, plus 0.5 for a reversed-directioned association. The path is translated into a read-only MongoDB query, with a
\texttt{\$lookup} for each association. The query is executed and the result can be downloaded as JSON. This simple heuristic is not a complete query engine, but shows the use of the harvested KB. An agent could extend it to natural
language, recognising the attributes and conditions of a user's question in the pseudo-graph (through named-entity
recognition), and use the same mechanism to convert it to a MongoDB query. The source database is thus shielded from direct exposure to the agent.

% ===============================================================================
\section{Implementation and Demonstration}
% ===============================================================================

\begin{figure*}[t]
  \centering
  \includegraphics[width=0.78\textwidth]{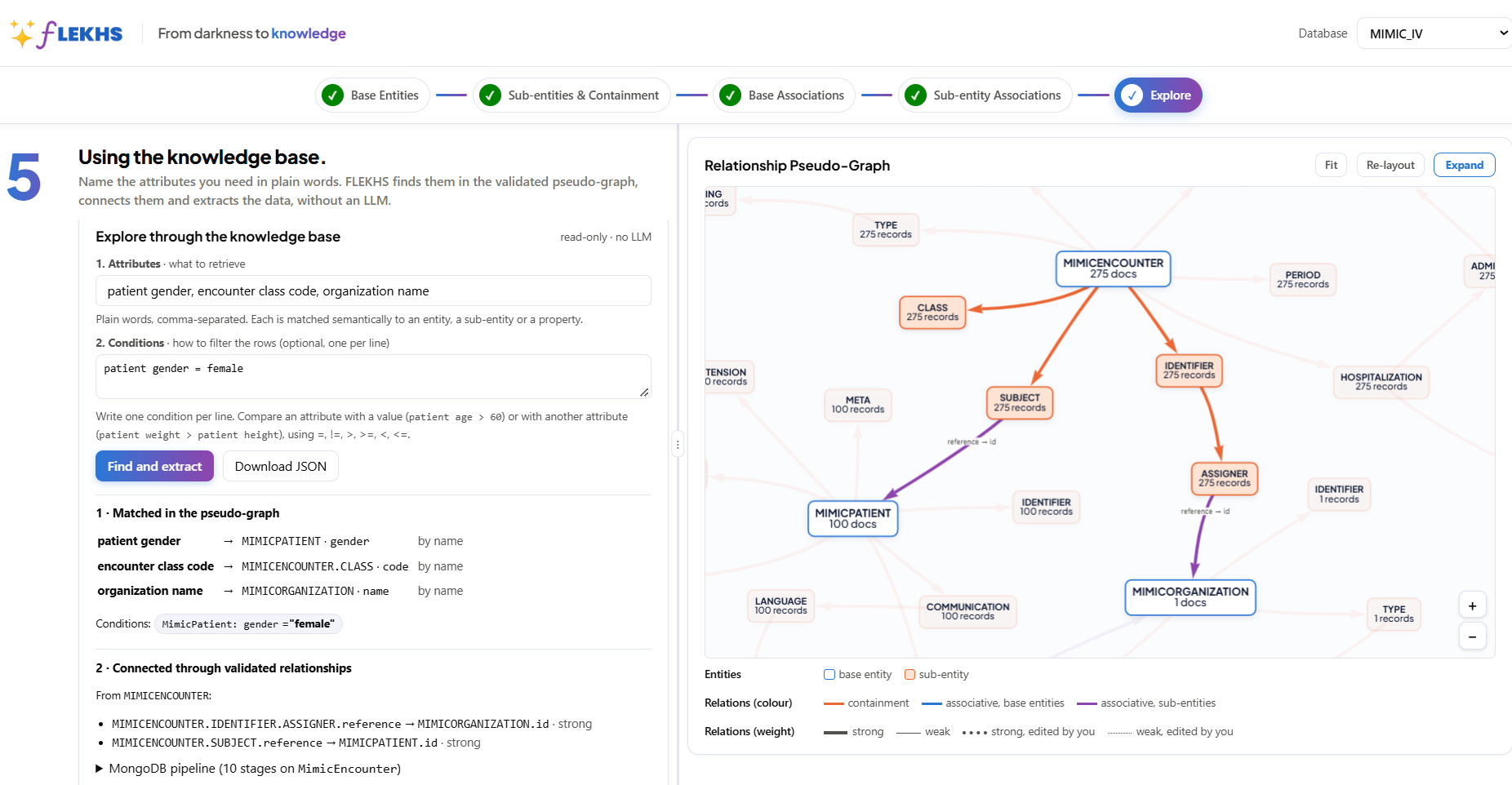}    
  
  \caption{Step~5 of the \sys{} interface on MIMIC-IV. The user queries the KB through attributes and conditions, gets the response along with explanation and visualization of the pseudo-graph traversed.}
  \label{fig:pseudograph}
\end{figure*}

\begin{table*}[t]
  \caption{KBs harvested from the Three Datasets. Each Cell Gives the Number Identified by
    \sys{}, with the Revisions Made by the Human in Parentheses (Additions in Green, Removals
    in Red, Changes in Orange).}
  \label{tab:results}
  \centering
  \setlength{\tabcolsep}{2pt}
  \begin{tabular*}{\textwidth}{@{\extracolsep{\fill}}ll ccc cc c@{}}
    \toprule
    & & \multicolumn{3}{c}{Entities} & \multicolumn{2}{c}{Relationships} & \\
    \cmidrule(lr){3-5}\cmidrule(lr){6-7}
    Dataset & Structure & Base entities & Sub-entities & Properties
      & Parameters & Associations & Final Validation \\
    & & \footnotesize identified & \footnotesize identified
      & \footnotesize identified &
      & \footnotesize identified & \\
    \midrule

    CMI-PB~\cite{shinde2024multi} & relational
      & \cv{11}{\minus{1}} & \cv{00}{} & \cv{59}{\minus{2}} & -- & \cv{09}{} & \cmark \\
    MIMIC-IV~\cite{PhysioNet-mimic-iv-fhir-demo-2.1.0} & relational and nested
      & \cv{13}{\minus{10}} & \cv{37}{\minus{5}} & \cv{62}{\minus{6}} & \pchg{\tau_I}{0.20} & \cv{03}{} & \cmark \\
    IMpower150~\cite{das2026multimodal} & nested
      & \cv{03}{\minus{2}} & \cv{40}{} & \cv{144}{} & -- & \cv{00}{} & \cmark \\
    \bottomrule
  \end{tabular*}
\end{table*}

\sys{} runs as a local web application connected to a MongoDB server, where the user follows the
four steps while the pseudo-graph develops, and then explores the data in Step~5 (Fig.~\ref{fig:pseudograph}). The three datasets below have
different schema types, each imported with one collection per entity and no key, index or schema.
Table~\ref{tab:results} summarises, for each, what \sys{} proposed and what the user changed.

\subsection{Scenario 1: Relational Data (CMI-PB)}

CMI-PB~\cite{shinde2024multi} is a multi-omics resource from a pertussis booster vaccination cohort,
relational at its source but published through its API as one JSON entity per table. It becomes 11
collections of flat documents, from \texttt{SUBJECT} (172) to \texttt{PBMC\_GENE\_EXPRESSION}
(41.6 million), linked only by shared values. In Step~1, the user removes the base entity
\texttt{T\_CELL\_POLARIZATION}. In Step~2, the user deselects the properties
\texttt{gating\_definition} and \texttt{gating\_method} proposed for the entity \texttt{CELL\_TYPE}.
In Step~3, \sys{} proposes nine strong associations, and the user
accepts them. In Step~4, \sys{} finds nothing more, and the user validates the pseudo-graph.
In Step~5, the user tests interacting with the KB by asking a query with the attributes \emph{patient sex, cell type name}, and the condition
\texttt{cell type name = Monocytes}. \sys{} correctly matches \emph{patient sex} to
the property \texttt{SUBJECT.biological\_sex}, and \emph{cell type name} to the entity \texttt{CELL\_TYPE}. Then it calculates the least-cost path between
\texttt{SUBJECT} and \texttt{CELL\_TYPE} by joining \texttt{PBMC\_CELL\_FREQUENCY} to
\texttt{CELL\_TYPE}, and \texttt{SPECIMEN} to \texttt{SUBJECT}. It then translates the user query into a MongoDB query and retrieves the results.

\subsection{Scenario 2: Relational and Nested Data (MIMIC-IV on FHIR)}

From the PhysioNet demo~\cite{PhysioNet-mimic-iv-fhir-demo-2.1.0}, 13 FHIR resource types were
imported, one collection each. Their documents nest objects and lists, and refer to each other
through compound values such as \texttt{Patient/XXX}. In Step~1, the user keeps three of them,
\texttt{MIMICPATIENT} (100), \texttt{MIMICENCOUNTER} (275) and \texttt{MIMICORGANIZATION} (1). In
Step~2, the user
deselects the sub-entities \texttt{PRIORITY}, \texttt{SERVICEPROVIDER} and \texttt{SERVICETYPE} of the
entity \texttt{MIMICENCOUNTER}. In Step~4, \sys{} proposes three associations involving sub-entities, two of them strong and one of them weak.
As a domain expert, the user identifies that the weak association from \texttt{MIMICORGANIZATION}.\texttt{SUBJECT} to \texttt{MIMICORGANIZATION} should be strong.
Instead of changing the weight manually, the user lowers the inclusion threshold, $\tau_I$ from 0.80 to 0.20, and observes that the weak association now becomes strong. 
After validating the pseudo-graph, the user tries a query in Step~5 (Fig.~\ref{fig:pseudograph}),
with the attributes \emph{patient gender, encounter class code, organization name} and the condition
\texttt{patient gender = female}. Even if the attributes were a bit vague, the SLM semantically matches the first to \texttt{MIMICPATIENT.gender}, the second to \texttt{MIMICENCOUNTER.CLASS.code}, and the third to \texttt{MIMICORGANIZATION.name}. The query returns 50 of the 100 patients by traversing the graph through the validated relationships.

\begin{lstlisting}[style=json,caption={Shape of a nested IMpower150 patient document.},label={lst:impower},float=t]
{ "patient_id": ...,
  "clinical_data": {              
    (*\jsub{sex\_female}*): ..., (*\jsub{age}*): ..., ... },
  "output": {                    
    (*\jsub{OS\_event}*): ..., (*\jsub{PFS\_event}*): ...,
    (*\jsub{OS\_time\_rebaselined (time\_series)}*): {
      (*\jsubsub{BL}*): ..., (*\jsubsub{C2D1}*): ..., (*\jsubsub{C3D1}*): ..., (*\jsubsub{C4D1}*): ... },
    ... },
  "aggregated_data": {            
    (*\jsub{ct\_DNA\_concentration (time\_series)}*): { ... },
    ... },
  "gene_data": {                 
    (*\jsub{TP53}*): { (*\jsubsub{Max of VAF (time\_series)}*): { ... } },
    ... } }
\end{lstlisting}

\subsection{Scenario 3: Nested Data (IMpower150)}

From experiments on the phase~III trial NCT02366143~\cite{das2026multimodal}, three collections were
created. The user is only interested in the collection (base entity) \texttt{IMPOWER150}, which holds the
clinical, aggregated and gene mutation features of the 398 patients alive at Cycle~3. The collection has one document per
patient whose modalities and time series are nested objects (Listing~\ref{lst:impower}). In Step~1,
the user keeps only this base entity, then in Steps~2 to~4 accepts every proposal and validates the
final pseudo-graph. In Step~5, they search for the attributes \emph{patient age, ctDNA concentration} with the conditions \texttt{age > 40} and
\texttt{ctDNA concentration C3 < ctDNA concentration C2}. Finally, the translated MongoDB query returned 222 of the 398 patients that satisfy these conditions.

% ===============================================================================
\section{Conclusion and Future Work}
% ===============================================================================

\sys{} harvests a KB inside MongoDB, recovering relationships between entities from three explainable criteria computed on samples, with every step
reviewed and recorded, so that a resulting pseudo-graph can be trusted and audited. The scenarios show that the
same KB works equally well for handling relational, mixed, and nested clinical data. In the future, an agent can interact with the pseudo-graph to translate natural language
questions into a set of valid attributes and conditions, which would be used as in Step 5, to translate to a MongoDB query. Clinicians would therefore be able to interact with an agent to retrieve information from the database, get explanations on how the answer was derived while mitigating risk about confidential data exposure beyond the organization's server.

\bibliographystyle{IEEEtran}
\bibliography{references}

\begin{thebibliography}{1}
\providecommand{\url}[1]{#1}
\csname url@samestyle\endcsname
\providecommand{\newblock}{\relax}
\providecommand{\bibinfo}[2]{#2}
\providecommand{\BIBentrySTDinterwordspacing}{\spaceskip=0pt\relax}
\providecommand{\BIBentryALTinterwordstretchfactor}{4}
\providecommand{\BIBentryALTinterwordspacing}{\spaceskip=\fontdimen2\font plus
\BIBentryALTinterwordstretchfactor\fontdimen3\font minus
  \fontdimen4\font\relax}
\providecommand{\BIBforeignlanguage}[2]{{%
\expandafter\ifx\csname l@#1\endcsname\relax
\typeout{** WARNING: IEEEtran.bst: No hyphenation pattern has been}%
\typeout{** loaded for the language `#1'. Using the pattern for}%
\typeout{** the default language instead.}%
\else
\language=\csname l@#1\endcsname
\fi
#2}}
\providecommand{\BIBdecl}{\relax}
\BIBdecl

\bibitem{edge2024graphrag}
D.~Edge \emph{et~al.}, ``From local to global: A {GraphRAG} approach to
  query-focused summarization,'' \emph{arXiv preprint arXiv:2404.16130}, 2024.

\bibitem{baazizi2019parametric}
M.-A. Baazizi, D.~Colazzo, G.~Ghelli, and C.~Sartiani, ``Parametric schema
  inference for massive {JSON} datasets,'' \emph{The VLDB Journal}, vol.~28,
  no.~4, pp. 497--521, 2019.

\bibitem{liu2025magneto}
Y.~Liu \emph{et~al.}, ``Magneto: Combining small and large language models for
  schema matching,'' \emph{PVLDB}, vol.~18, no.~8, pp. 2681--2694, 2025.

\bibitem{seedat2025bootstrapping}
N.~Seedat and M.~van~der Schaar, ``Bootstrapping self-improvement of language
  model programs for zero-shot schema matching,'' in \emph{Proc. ICML}, ser.
  PMLR, vol. 267, 2025.

\bibitem{tripathi2026join}
S.~Tripathi, R.~Shetye, S.~Qiao, and A.~Jindal, ``Scalable join inference for
  large context graphs,'' \emph{arXiv preprint arXiv:2603.04176}, 2026.

\bibitem{shinde2024multi}
\BIBentryALTinterwordspacing
P.~Shinde \emph{et~al.}, ``A multi-omics systems vaccinology resource to
  develop and test computational models of immunity,'' \emph{Cell Rep.
  Methods}, vol.~4, no.~3, 2024. [Online]. Available:
  \url{https://www.cmi-pb.org/data}
\BIBentrySTDinterwordspacing

\bibitem{PhysioNet-mimic-iv-fhir-demo-2.1.0}
\BIBentryALTinterwordspacing
A.~Bennett \emph{et~al.}, ``{MIMIC-IV} clinical database demo on {FHIR},''
  \emph{PhysioNet}, Aug. 2025, version 2.1.0. [Online]. Available:
  \url{https://physionet.org/content/mimic-iv-fhir-demo/2.1.0/fhir}
\BIBentrySTDinterwordspacing

\bibitem{das2026multimodal}
J.~Das, A.~Mamann, F.~Bugiotti, and P.-H. Courn{\`e}de, ``Multimodal survival
  analysis on hierarchical representation of clinical trial data,'' in
  \emph{European Conference on Advances in Databases and Information
  Systems}.\hskip 1em plus 0.5em minus 0.4em\relax Springer, 2026, pp.
  117--126.

\end{thebibliography}

\end{document}